# Claustrum identity-defined molecular templates of HAP constituents align with individual MRI-defined human brain connectomes in 1,135 people

**Gennadi V. Glinsky**
Institute of Engineering in Medicine, University of California, San Diego, La Jolla, California, USA
Correspondence: genlighttech@gmail.com

## Abstract

Identifying molecular processes associated with human brain connectivity would connect macroscale imaging phenotypes with mechanisms of regional differentiation and synaptic organization. Recent studies of hybrid assembly pathways (HAP) of endogenous multiprotein complexes nominate transcription-factor and protein-interaction networks as candidate contributors. Individual-by-individual analyses of MRI-derived structural connectomes from 1,135 individuals were conducted, comprising 1,065 Human Connectome Project (HCP) participants and 70 Lausanne project participants. Following an extensive exploratory search across global transcriptomic representations and endpoints of protein-protein-interactions, analyses were focused on consensus templates of HAP constituents defined by claustrum-referenced expression identities in six cerebral lobes. Individual 68-parcel cortical connectomes were summarized as 15 between-lobe connectivity categories. In human population molecular correlates of between-lobe connectivity were identified. MRI connectomes of every participant in both cohorts had a positive raw Pearson alignment with every identity to claustrum-defined HAP constituents’ template, and all remained positive after fixed-distance adjustment. Reported herein the union molecular connectome reference contained a panel of 63 identity to claustrum referenced differential gene expression-defined HAP constituents. Its median individual correlation was .841 in HCP, with interquartile range .812–.869, and .624 in Lausanne. All correlation coefficients of HCP union, TF–TF family members and members of TF-HUB protein family exceeded .5; coefficients of the principal-initiator TF family exceeded .5 in 99.8% of HCP participants. Distance adjustment preserved these patterns. Alignment varied along continuous reference distributions without establishing discrete participant classes. Searches for specific dimers or multiprotein complex-level explanations did not yield statistically significant molecular leads, and six-lobe assignment tests did not establish marker-template anatomical specificity at 5% false discovery rate. These findings document pervasive positive correspondence between a small panel of identity to claustrum-defined HAP constituents and individually measured human brain MRI-defined between-lobe connectomes. They identify a continuous molecularly annotated imaging reference for mechanistic investigation and outcome-linked evaluation, without establishing causal determinants or clinical utility.

# Introduction

Discovering molecular determinants of the MRI-defined human brain connectome would provide a link between genomic and proteomic regulation and the organization of an individual human brain. Population-scale MRI resources now make it possible to study connectivity in large numbers of people, while spatially resolved transcriptomic atlases describe the molecular specialization of brain structures [1,2]. Connecting these levels could help explain how brain developmental regulatory programs relate to the structural-functional architecture observed in living individuals. It would also create a basis for testing whether departures from a shared molecularly annotated brain connectivity pattern accompany disease or changes in function. The relevant first question is whether a molecular reference corresponds to individual human connectomes with sufficient consistency and magnitude to justify those subsequent investigations.

Relationships between transcriptional organization and human brain networks have already been documented. Correlated regional gene expression recapitulates aspects of functional-network organization, and human structural network hubs show transcriptional coupling together with genetic influences on their connectivity [3,4]. These observations support the search for molecular processes that organize connectivity, while leaving open which particular regulatory systems contribute to the observed relationships [5]. A general expression–connectivity association and identification of its molecular determinants are different achievements. The latter requires moving from distributed transcriptional similarity toward biologically defined networks whose predicted anatomical patterns can be evaluated against measured connectivity.

Protein–protein interaction (PPI) networks offer one route between gene regulation and the structural-functional organization of neural tissue. Transcriptional programs contribute to cortical arealization, establishing molecular differences among developing regions [6]. At the synapse, defined sets of interacting proteins assemble into specialized molecular compartments. Experimental reconstitution of postsynaptic densities has demonstrated that their constituents can organize into higher-order protein assemblies through phase separation [7]. These findings place regional transcriptional regulation and synaptic multiprotein organization at different, connected levels of the biological problem. A candidate molecular framework spanning these levels is therefore of interest even when the initiating mechanism and its consequences for macroscale connectivity remain to be tested directly.

Recent observations provide several lines of motivation for examining PPI-cascade constituents of Hybrid Assembly Pathways (HAP) of endogenous multiprotein complexes in this context. Experimental studies have implicated LINE-1-derived regulatory activity in neural progenitor maintenance and early human brain development [8,9]. Comparative genomic analyses identified transposable-element-associated transcription-factor binding networks at brain-development regulatory regions and described human-specific quantitative differences along primate evolutionary trajectories [10]. These results connect chromosome naïve networks of transposable-element-derived regulatory sequences with developmental transcriptional programs; they do not, by themselves, establish an assembly mechanism for endogenous protein complexes.

The HAP model extends this regulatory framework by proposing that DNA-bound initiator transcription factors can nucleate cascades of protein-protein interactions (PPI) that generate candidate protein dimers and support subsequent multiprotein assembly [11]. The model distinguishes principal and complementary initiator transcription factors (TF) families and two PPI cascade branches, one associated with TF–TF interactions and the other with protein-protein interaction hubs. Reported enrichment patterns link TF constituents to regional neuroanatomical transcriptional signatures and hub constituents to synaptic structures [11]. Thus, the proposed pathway places human brain regional identity and synaptic molecular organization within a common genomic and proteomic regulatory framework. Its constituent proteins may also influence brain development through their established regulatory functions, in alignment with or independently of whether the proposed transposon-derived DNA-templated initiation sequence of protein-protein interactions (PPI) is confirmed experimentally.

Two recent reports broaden the biological contexts in which this framework appears relevant and can be examined experimentally. A comprehensive human atlas-cell-type analysis evaluated transcript expression-compatible cascade engagement across 154 cell types of the Human Protein Atlas and reported identification of cell lineage-associated pools of protein dimers and multiprotein-complex profiles [12]. A subsequent liquid-liquid phase-separated condensate-focused analysis reported enrichment of condensate-forming proteins and pathogenic condensate-disrupting variants among HAP cascade constituents and nominated candidate heterodimers for mechanistic follow-up studies [13]. Together with the brain development findings and synaptic organization observations, results reported in these contributions motivate testing HAP-associated molecular organization against human brain connectivity; they should not be interpreted as an attempt of independent experimental demonstrations that HAP activity determines MRI-defined brain connectomes.

The human MRI setting also permits a distinction that is important for interpreting the result. A molecular relationship may be expressed as a shared positive reference across individuals rather than as segregation into molecularly defined participant groups. A continuous relationship could be useful for investigating relative alignment and departures from an observed reference range, even if no categorical boundary exists. Establishing that pattern requires examining each person’s connectome rather than relying exclusively on the graph obtained by averaging many people.

In this study, an extended, multistage search for molecular correlates of human MRI-derived structural connectivity was undertaken, examining general transcriptomic similarity, HAP-family representations and candidate PPI-dimer and multiprotein-complex endpoints. We then characterized identity to claustrum-referenced HAP constituents’ templates in individual-by-individual analyses of connectomes from 1,135 people investigated in two distinct cohorts. The principal result is pervasive positive alignment of all five fixed molecular templates of HAP constituents with individual between-lobe connectivity profiles, including persistence alignments after fixed-distance adjustment. The HAP union molecular connectome reference contained a panel of 63 claustrum differential gene expression-defined HAP constituents. Its median individual correlation was .841 in HCP, with interquartile range .812–.869, and .624 in Lausanne. All correlation coefficients of HCP union, TF–TF family members and members of TF-HUB protein family exceeded .5; coefficients of the principal-initiator TF family exceeded .5 in 99.8% of HCP participants. Distance adjustment preserved these patterns. Alignment varied along continuous reference distributions without establishing discrete participant classes. Reported herein the resulting continuous reference distributions capture the intriguing cross-person regularity of positive associations of defined molecular templates and between-lobe MRI-defined connectomes, which should be distinguished from the more demanding questions of molecular specificity and causal mechanisms.

# Results

## Positive HAP-template alignment is present in each of 1,135 individual human connectomes

We analyzed a structural connectome from each of 1,065 HCP participants and each of 70 Lausanne participants [14,15]. The two cohorts therefore contributed 1,135 individual MRI connectome analyses from different human beings. Each connectome was aligned to 68 cortical parcels and summarized in 15 between-lobe categories. The five molecular templates were fixed across individuals and were constructed from the claustrum and six-lobe marker sets intersected with the catalogues of four families of HAP constituents.

Extended, multistage search for molecular correlates of human MRI-derived structural connectivity culminated in a series of intriguing observations. Every participant in both cohorts had positive raw Pearson alignment with every HAP family template analyzed in this study (Figure 1). This observation applied to the union of HAP constituents and to each of the four HAP constituents’ family: principal-initiator TFs (designated P545), complementary-initiator TFs (C171), TF–TF PPI cascade branch (T245), and TF-HUB proteins PPI cascade branch (H350). It was not restricted to a subset of participants with particularly high coefficients.

The magnitudes of associations were substantial for several HAP family templates. In HCP cohort, median union alignment was $r=.841$, with interquartile range .812–.869, 5th–95th percentiles .760–.898 and full observed range .536–.939. Median P545 (principal initiator TFs), T245 and H350 correlations were .776, .858 and .840, respectively. C171 (complementary initiator TFs) also showed uniformly positive alignment, with median $r=.427$. Lausanne cohort participants had positive coefficients for all templates in every participant, with median union $r=.624$ and 5th–95th percentiles .504–.719 (Table 1).

**Table 1. Individual Pearson alignment distributions and persistence after distance adjustment.** Brackets contain 5th–95th participant percentiles, not confidence intervals. Template sizes are claustrum identity-reference HAP marker counts, not full catalog sizes.

| Template | Reference genes | HCP raw median [5th–95th] | HCP distance-adjusted median | Lausanne raw median [5th–95th] | Lausanne distance-adjusted median |
| --- | ---: | ---: | ---: | ---: | ---: |
| Union | 63 | .841 [.760–.898] | .831 | .624 [.504–.719] | .657 |
| P545 | 35 | .776 [.680–.847] | .761 | .582 [.440–.676] | .604 |
| C171 | 6 | .427 [.313–.548] | .658 | .674 [.578–.770] | .768 |
| T245 | 16 | .858 [.769–.915] | .852 | .610 [.489–.725] | .628 |
| H350 | 20 | .840 [.755–.895] | .825 | .554 [.410–.669] | .572 |

The fractions above a descriptive $r=.5$ benchmark further illustrate the breadth of the observed correspondence. In HCP, all union, T245 and H350 correlations exceeded .5; P545 exceeded .5 in 1,063 of 1,065 participants, or 99.8%. C171 exceeded .5 in 163 HCP participants but remained positive in all 1,065. The result is therefore a population-wide positive relationship with family-specific differences in magnitude, rather than universally high coefficients of identical size (Figure 1; Table 2).

## All participants remain positively aligned after fixed-distance adjustment

We next removed the linear contribution of mean MNI distance across the 15 lobe-pair categories from both the molecular template and each participant’s connectivity profile. Every participant remained positively aligned with every template (Figure 2). In HCP, median union correlation changed from .841 to .831. Median T245 changed from .858 to .852 and median H350 from .840 to .825. Every HCP participant retained a distance-adjusted coefficient above .5 for these three molecular templates of HAP constrituents.

Interestingly, the C171 pattern became stronger after adjustment: its median increased from .427 to .658 in HCP and from .674 to .768 in Lausanne. Adjusted C171 exceeded .5 in 1,058/1,065 HCP participants and 70/70 Lausanne participants. P545 adjusted coefficients exceeded .5 in 1,062 HCP participants. Thus, the positive relationships are not eliminated by the specified distance covariate, although adjustment changes their relative magnitudes.

**Table 2. Exact participant counts exceeding $r=.5$.** All participants in both cohorts exceeded zero in every raw and distance-adjusted comparison. The .5 threshold describes magnitude and is not a clinical decision boundary.

| Cohort | Template | Raw $r>.5$ | Distance-adjusted $r>.5$ |
|---|---|---:|---:|
| HCP | Union | 1,065/1,065 | 1,065/1,065 |
| HCP | P545 | 1,063/1,065 | 1,062/1,065 |
| HCP | C171 | 163/1,065 | 1,058/1,065 |
| HCP | T245 | 1,065/1,065 | 1,065/1,065 |
| HCP | H350 | 1,065/1,065 | 1,065/1,065 |
| Lausanne | Union | 66/70 | 69/70 |
| Lausanne | P545 | 60/70 | 63/70 |
| Lausanne | C171 | 70/70 | 70/70 |
| Lausanne | T245 | 64/70 | 67/70 |
| Lausanne | H350 | 56/70 | 61/70 |

A rank-correlation sensitivity supported the positive union relationship: HCP median Spearman $\rho$ was .743 before and .734 after ranked-distance adjustment; corresponding Lausanne medians were .499 and .516. These sensitivities change the association metric without selecting a different marker set.

## Small claustrum-referenced marker sets define the shared anatomical pattern

The identified brain region-specific gene expression signatures contain 1,106 claustrum markers and 923–1,005 markers for each of six lobes (Methods). Intersecting the claustrum markers with the catalogs of four HAP families identified 63 union markers, including 35 P545, 6 C171, 16 T245 and 20 H350 markers. Note, that the families overlap, so their counts are not additive. Across the six lobes, 41 distinct union markers were shared with at least one lobe, contributing 166 lobe–gene records.

For the union, shared lobe–claustrum counts were 28 Frontal, 28 Temporal, 27 Parietal, 24 Occipital, 35 Insula and 24 Limbic. Dividing by the 63-marker claustrum reference yielded lobe percentages of 44.44%, 44.44%, 42.86%, 38.10%, 55.56% and 38.10%. Each lobe-pair template value was the arithmetic mean of its endpoint percentages. Claustrum was a molecular identity reference; a claustrum MRI node or direct claustrum-to-lobe connection was not required for these analyses.

The corresponding participant-number-weighted group-graph union correlation was $r=.859$ (Figure 4). Separate-cohort group coefficients were .858 for HCP and .683 for Lausanne cohort. These results provide group-level context for the individual observations, but the group coefficient is not the mean or median individual coefficient: ranking an averaged graph and averaging within-person ranks are analytically different operations.

## Continuous reference profiles capture both shared direction and individual variation

The uniformly positive direction did not imply identical connectomes. Union coefficients spanned .536–.939 in HCP, and the family profiles varied among participants. Empirical percentile curves retained this variation while showing that the entire observed distribution remained positive (Figure 3). Such curves describe relative alignment within a cohort and template without imposing categorical boundaries.

Principal component analysis of five standardized Fisher-transformed raw Pearson scores explained 62.46% of HCP alignment-score variance on the first component and 19.11% on the second. The first component mainly reflected shared union/P545/T245/H350 alignment, whereas the second was dominated by C171 family. These percentages refer to variance among the five alignment scores, not to variance of the complete connectome. C171’s molecular template is coarse—five lobes share the same percentage and Limbic has a lower percentage—so the second direction should not be interpreted as a finely resolved cellular mechanism.

Separate cohort references remained necessary. Lausanne had lower median union alignment but higher median C171 alignment than HCP. These differences show that common positive direction can coexist with cohort-dependent magnitude and family ordering. They cannot be assigned a biological or clinical explanation from the available participant metadata.

## The continuous alignment gradient is not fully accounted for by simple edge density

Between-person edge detection was assessed using ipsilateral and contralateral positive-edge density. Together, these covariates accounted for 18.2% of HCP union Fisher-score variance, 19.7% for P545, 6.0% for C171, 19.0% for T245 and 8.0% for H350. The union’s raw-versus-density-residual score ordering remained strongly associated, Spearman $\rho=.900$. Simple density therefore accounted for part, but not all, of the observed alignment variation. Residual variation cannot automatically be assigned a biological origin because other acquisition and participant covariates were unavailable.

Exploratory clustering did not provide a stronger description than the continuous profiles. HCP K-means selected two groups, but its maximum silhouette was not unusual under the conditional continuous-feature reference, $p=.130$, with BH $q=.700$ across eight clustering tests. The density-residual version had $p=.350$ and $q=.700$. Gaussian mixtures favored three HCP components by ordinary BIC, yet their improvements were also unexceptional under the template-aware reference, $p=.305$ before and .210 after density adjustment. Lausanne mixtures favored one component. These findings do not establish discrete classes; however, they do not reduce the importance of the positive relationship observed in every person.

## An extensive molecular search preceded characterization of the individual reference

The genetic marker analysis followed an iterative search across molecular representations rather than a single attempt to correlate one gene list with connectivity. The search included regional and six-lobe quantitative expression, individual and combined HAP families, inferred cascade dimers, and CORUM complex-engagement profiles. Analyses examined conditional associations and alternative anatomical controls, with held-region or held-category checks where feasible. These analyses were exploratory stages of the project, not a preregistered sequence or a series of independent replications.

Observed general transcriptional similarity supplied one positive context. In 30 well-sampled left cortical regions, continuous similarity across 8,978 genes retained distance-adjusted correlations of $\rho=.131$ in HCP and .130 in Lausanne, with profile-assignment $p=.0008/.0060$ and BH $q=.0060/.0144$ across the 12-test primary family. Full top-4,000-panel overlap also passed that BH correction in both cohorts. The effect was modest: continuous similarity added approximately .0143/.0135 fitted rank-space $R^2$ beyond distance. At six-lobe resolution, the full 20,736-gene quantitative representations did not resolve corresponding anatomical localization under exact profile assignments.

More specific PPI-based searches were demanding. A full initiator-cascade inventory contained 10,843 distinct catalog pairs, of which 1,357 had nonzero capacity in at least two lobes and were informative under a both-lobes capacity rule. Joint HCP–Lausanne screening, with exact six-profile reassignment and correction for selection across pairs and two capacity rules, yielded no significant molecular lead. Candidate-complex analyses and comparisons of molecular endpoints with a separate cross-species framework likewise did not establish corrected convergence. Molecular endpoint comparisons did not equate human MRI tractography weights with animal tracer measurements.

Summarized in the Table 3 different stages of the extended search executed in this study clarifies the level at which the current positive observations and conclusions are supported. The study documents an individual-level molecularly annotated anatomical regularity. It does not identify one causal dimer or complex that explains the regularity.

**Table 3. Representative stages of the extensive exploratory molecular search.** These rows summarize different gene populations and endpoints; their test statistics are not interchangeable.

| Search stage | Molecular scope | Main outcome |
| --- | --- | --- |
| General regional transcription | 8,978 genes; 30 left cortical regions | Positive distance-adjusted association in both MRI cohorts; BH-supported within the declared 12-test family |
| Regional HAP-family/PPI/complex models | Four constituent catalogs, inferred dimers and CORUM representations | No corrected family- or assembly-specific lead |
| Full quantitative lobe analyses | 20,736 measured genes; six donor-balanced lobe profiles | No resolved anatomical localization of the multicomponent model under exact reassignment |
| Complete cascade-pair screen | 10,843 catalog pairs; 1,357 informative under the both-lobes rule | No selection-adjusted pair discovery |
| Brain region specific individual references | Five fixed templates; 1,135 individual MRI profiles | Positive raw and distance-adjusted Pearson alignment in every participant for every template |

## Cross-person consistency and anatomical specificity answer different questions

The observed highly consistent positive association across all individuals is a direct description of the 1,135 MRI profiles. We also asked whether the particular six-lobe molecular assignment was unusually aligned relative to alternative whole-profile placements. For the HCP median union raw Pearson statistic, the exact two-sided assignment $p=.02778$, with BH $q=.10317$ across 20 cohort-specific median-localization comparisons. The participant-weighted group union had $p=.02778$ and $q=.08333$ across its 20-test family. No marker-template localization comparison passed 5% FDR in the declared families.

These results set the specificity boundary without changing the participant-wide observation. The individual coefficients establish consistent correspondence to the fixed template. Anatomical reassignments ask whether that placement is unusual among other placements of the same profile. The extensive exploratory history also means that these correction families should not be interpreted as covering every representation examined during the project. A new cohort evaluated with a locked marker definition and a defined alternative-gene-set comparison is needed for a confirmatory specificity claim.

# Discussion

## A molecularly annotated reference expressed across individual human connectomes

The principal finding is that five small HAP constituents-associated gene-marker templates align positively with individually measured MRI connectivity profiles in all 1,135 people examined, with the same positive direction preserved after fixed-distance adjustment. Several molecular templates have large individual coefficients in HCP, including union median $r=.841$, and their distributions remain positive throughout the observed range. The finding therefore extends beyond a correlation in an averaged connectome: it describes the relationship separately in each person’s MRI-derived anatomical profile.

This distinction matters biologically. A proposed molecular framework for brain organization should have a relationship to the anatomy of individual brains, not depend entirely on averaging away interindividual differences. Here, a shared molecular reference corresponded to each individual’s between-lobe connectivity pattern while permitting continuous variation in degree of alignment. The result identifies an anatomical feature of the observed MRI populations that a mechanistic explanation must account for. It does not imply that every regional connection is predicted accurately, because the tested profiles were aggregated into 15 lobe-pair categories.

## Developmental regulation and multiprotein organization provide a testable context

The present findings connect to several developing lines of HAP research. Comparative analyses place related TF networks within primate brain-development regulatory regions [10]. The HAP formulation links initiator TFs to two candidate PPI branches whose reported enrichments concern regional neuroanatomical signatures and synaptic structures [11]. Recent cell-type and condensate studies extend those candidate interactions to transcript-compatible proteomic contexts and disease-associated assembly constituents [12,13]. The positive MRI correspondence adds a macroscale human anatomical observation to that program.

These sources provide different forms of evidence, not equivalent demonstrations of one mechanism. The developmental and synaptic literature establishes biological processes that can connect regional differentiation to protein assembly [6–9]. The HAP publications nominate a particular organizational model. Present MRI analysis tests correspondence of selected constituents with anatomy. A direct experiment would need to perturb a defined regulatory or interaction step and establish its effects on neural development or connectivity. The observed MRI regularity gives that experimental question a human anatomical target.

## What the extended search taught us

The project’s repeated attempts to identify a specific molecular lead were informative because they separated broad correspondence from mechanistic attribution. Conditional model contributions were affected by correlated expression-derived predictors. Candidate dimers often shared the same coarse lobe-reach pattern, preventing their MRI associations from distinguishing one interaction from many alternatives. Complex-engagement profiles reflected available transcript-derived constituents rather than measured assemblies. Increasing model detail did not reliably produce a more specific molecular explanation.

The supplied-marker representation addressed a different question. It asked whether small HAP constituents-associated marker profiles, normalized to a common claustrum identity reference, corresponded to each individual’s interlobe connectivity pattern. The resulting coefficients were much larger than those from an earlier application of the same arithmetic-mean construction to quantitative top-4,000 lobe panels: the participant-weighted union coefficient was approximately .187 with those panels and .859 with the supplied markers. This comparison demonstrates sensitivity to the molecular population and representation; it does not establish that one representation is intrinsically superior or that the difference has been tested formally. Reporting the exploratory history is necessary for interpreting both the positive result and its next validation step.

## A continuous positive reference can be biologically informative and clinically relevant

The reference distributions quantify the degree to which a person’s connectivity profile follows the fixed HAP constituents-associated anatomical pattern. Relative position within such a distribution, or selective departure in a family profile, is an observable imaging phenotype. It can be investigated longitudinally or in clinically characterized cohorts without requiring a biologically arbitrary boundary between groups.

The immediate translational question is whether deviations from these profiles carry information about symptoms or subsequent outcomes beyond standard imaging and participant covariates. A useful test would lock the marker templates and MRI processing before evaluating an external, clinically characterized cohort. Reference calibration would need to accommodate acquisition differences and family structure. Repeated scans would determine whether individual positions are stable enough for the intended application. Associations with treatment response could then be tested prospectively. The current study supplies the observed continuous profiles motivating that work; it does not yet establish a diagnostic or prognostic instrument.

## What the additive marker template measures

The interpretation of the molecular score follows directly from its definition. A pair’s score is the average of its two endpoint percentages. Consequently, raw Pearson covariance between this template and MRI connectivity depends on each lobe’s molecular percentage and its incident connectivity strength. Insula has the highest union marker percentage and raises every template value incident to it. This is an interpretable aspect of the regional-strength correspondence, not evidence of pair-specific molecular complementarity.

The score does not measure identical gene expression in two people, an interaction between proteins located in different lobes, or direct MRI connectivity to claustrum. Nor does its claustrum identity normalization establish that the reference region is uniquely privileged over all other reference structures. Comparisons with alternative reference regions and expression-topography-matched gene sets, under a locked design, would test that specificity. These comparisons are distinct from demonstrating that the present fixed pattern is repeatedly observed across individual connectomes.

## Limitations and the boundary of the conclusion

The reported coefficients and exact positive counts are observed facts for the samples analyzed in this contribution, but the important feature of the analytical selection history of this study includes two independent cohorts of participants. The marker-lobe representations must not be conflated with quantitative expression measurements or with protein abundance in MRI participants.

The molecular resolution is six lobe connectivity profiles, and both hemispheres use the same reference for a given lobe. More detailed MRI parcellation does not provide finer molecular measurement. The 15 pair categories share lobes; anatomical reassignment rather than independent-edge significance tests was therefore used. The six-lobe assignments do not preserve full cortical spatial autocorrelation, and their corrected results did not establish localization specificity. Generic regional transcriptome associations provide useful context but do not prove that HAP family membership uniquely explains the strong marker-based correspondence.

The MRI cohorts differ in acquisition and processing. Rank normalization reduces raw weight-scale differences but does not remove all reconstruction effects. Diffusion tractography estimates macroscale structural pathways and is not a direct axonal count or equivalent to tracer-defined monosynaptic projections [17,18]. No functional connectivity was analyzed here, so structural-functional implications remain hypotheses and the Lausanne parcel-order linkage may require source-custodian confirmation. Individual motion/QC and family labels were unavailable for modeling and same-session coefficients do not establish scan–retest reliability.

These limits specify the claims that remain open. They do not erase the main observation: small, fixed HAP-associated marker profiles show positive correspondence with every individual MRI connectome profile in both observed cohorts, before and after the specified distance adjustment.

# Conclusions

Individual-by-individual analyses of MRI-defined connectome profiles from 1,135 different people from two different cohorts revealed highly consistent positive alignment with all five claustrum identity-referenced HAP constituents’ molecular templates in every participant. The correspondence persisted after fixed-distance adjustment and was large for several templates across the HCP cohort sample. The pattern of full distributions provide a continuous anatomical reference rather than requiring categorical participant segregation. The reported findings justify further investigation of HAP constituents-associated molecular organization in human brain architecture, while leaving causal determinants and clinical applications to direct mechanistic and outcome-linked studies.

# Materials and methods

## Study design and analytical scope

This contribution is a secondary computational analysis of human transcriptomic resources and individual human MRI-derived structural-connectivity matrices. HCP was the larger principal imaging cohort, and Lausanne provided a separately measured cohort comparison. The primary descriptive endpoint of the present marker analysis was each participant’s correlation with each fixed template. Historical molecular screens are reported as exploratory context. No animal tracer outcome entered the individual human MRI analysis, and no equivalence between tractography and physical projection tracing was assumed.

The principal descriptive figures were not new significance tests. Analyses did not assign a binomial p value to the count of positive participants. The number 1,135 identifies the people whose individual MRI profiles were evaluated; molecular template identities were held fixed across those evaluations. Anatomical placement, molecular specificity and participant clustering were assessed as separate endpoints.

## MRI data sources and cortical alignment

HCP-derived matrices were obtained from the public `brain_data_processing` distribution of reported structural connectomes [14]. The source archive contained 1,065 87×87 matrices, an atlas descriptor and participant identifiers. Its 19 subcortical entries occurred first. Stored upper-triangular weights were symmetrized, the cortical entries were extracted and the diagonal was excluded. Prior source verification matched the archive byte-for-byte to the repository file; no new acquisition or tractography was performed for the present analysis.

Lausanne matrices were obtained from the Griffa–Alemán-Gómez–Hagmann data deposit, *Structural and functional connectome from 70 young healthy adults*, DOI:10.5281/zenodo.2872624 [15]. Only scale-one structural matrices were analyzed. The deposit describes diffusion-spectrum imaging at 3 T and deterministic streamline tractography, with structural weights normalized for mean streamline length and regional surface area. Functional matrices were not used in the present study. Archive-local order indices were retained because the matrix file did not provide participant identifiers suitable for phenotype matching.

Cortical labels were aligned to the 68-region Desikan–Killiany representation [16]. The retained crosswalk assigned 20 Frontal, 14 Temporal, 12 Parietal, 8 Occipital, 2 Insula and 12 Limbic cortical parcels across both hemispheres. The 2,278 unique undirected cortical edges were retained for within-person ranking. Analyses used all 15 unordered between-lobe combinations, excluding within-lobe categories. The explicit crosswalk records cohort-specific indices and MNI-coordinate proxies derived from AHBA sample positions. The current linkage of the Lausanne matrix-to-label ordering uses a separately deposited atlas-order reference. No motion, family or clinical covariate fields were available in the matrices used here.

## Genetic marker populations and HAP constituents’ catalogs

The primary molecular input is reported in the Supplementary Table S1, using the full gene-symbol column from each brain region without further selection on MRI association, p value or fold change. The sizes of human brain region-specific panels of genetic markers are: 1,106 genes for Claustrum; and 980; 969; 962; 924; 923; and 1,005 genes for Frontal lobe; Temporal lobe; Parietal lobe; Occipital lobe; Limbic lobe; and Insula, respectively. Across all brain regions, there are 6,869 records and 2,459 distinct gene symbols. The analyzed canonical catalogs of HAP constituents contained 545 principal initiator TFs, 171 complementary initiator TFs, 245 constituents of the TF–TF PPI cascade branch and 350 members of the TF-HUB proteins PPI cascade branch, with a deduplicated union of 1,122 genes. Principal/complementary nomenclature follows the existing phenotype-enrichment partition; the MRI data did not define that partition. Lack of regional enrichment was not treated as absence of expression.

The exact protocols of data retrieval and processing are reported in the Supplementary Information. The descriptions include the exact source, reference population and selection procedure, including the differential-expression thresholds and donor treatment. The gene expression data were acquired during the April-May, 2026 time period. The resulting panels of up-regulated genes associated with specified human brain regions are reported in the Supplementary Table S1. Gene expression data associated with defined human brain regions were retrieved from the Allen Human Brain Atlas (AHBA) web site: Microarray Data :: Allen Brain Atlas: Human Brain: https://human.brain-map.org .

## Claustrum-referenced lobe and pair identities

Let C denote the claustrum marker set, $L_l$ the marker set for lobe l, and F a HAP catalog. Lobe identity was

[ P_{l,F}=100\frac{|L_l\cap C\cap F|}{|C\cap F|}. ]

The corresponding pair template was

[ M_{lm,F}=\frac{P_{l,F}+P_{m,F}}{2},\qquad l<m. ]

The denominator was fixed within a family. Family overlap was deduplicated for the union. Pair means were additive endpoint percentages, not Jaccard similarity, a product or the simultaneous overlap of genes across three structures. Claustrum supplied the transcriptomic reference and was not included as an MRI node. Integer numerator sums were formed before percentage division to preserve exact ties for rank-based calculations.

## Individual connectivity profiles and correlations

For participant s and cortical edge e, the structural weight $W_{se}$ was converted to an average-tie rank among all E=2,278 undirected cortical edges:

[ R_{se}=\frac{\operatorname{midrank}*{e}(W*{se})}{2,278}. ]

Zero-weight edges were included in the rank operation, not assigned zero afterward. For each between-lobe category, the ranks of all constituent cortical edges were averaged. This produced a 15-element vector $Y_s$ for each person. Categories were weighted equally in the subsequent template correlation, irrespective of the number of parcel edges used to estimate their means.

Raw Pearson alignment was the correlation of $Y_s$ with the 15-element M_F vector. For partial Pearson, both vectors were residualized on an intercept and fixed mean MNI distance for each lobe pair, then correlated. Spearman used average ranks of the vectors; partial Spearman residualized those ranks on an intercept and ranked distance. Thus, each participant had five templates × two correlation metrics × two distance conditions = 20 coefficients. The 1,135 participant records contained 22,700 coefficients in total. No individual-dyad p values were attached to them.

The current analysis read the retained subject-level 15-category exports generated from the source matrices. It did not require re-downloading or redistributing the raw MRI archives. Source index and density joins were checked one-to-one. All coefficients and 40 cohort/template/metric/adjustment distribution summaries were independently reconstructed from the retained features.

## Group summaries and cohort weighting

For group-level comparisons only, each cohort’s mean cortical graph was ranked across 2,278 edges. Corresponding rank fractions were combined using weights 1,065/1,135 and 70/1,135, then averaged within lobe categories. This is a participant-number-weighted combination of cohort graph summaries, not pooling of raw tractography weights or inverse-variance meta-analysis. Separate cohort estimates were retained. Its coefficients were not substituted for individual coefficients or treated as an additional cohort.

## Distributions and continuous-reference displays

Cohort-specific medians, interquartile ranges and 5th–95th participant percentiles summarized the individual scores. Exact counts above zero and .5 were calculated for raw and distance-adjusted Pearson. The .5 benchmark was descriptive and was not selected as a disease threshold. Reference curves connected observed coefficients sorted separately within each cohort, template and distance condition, with order positions spanning 0–100. They were not fitted normal distributions or tests of unimodality.

## Density sensitivity and alignment-score components

Each raw Pearson coefficient was Fisher-z transformed. Within each cohort, its transformed scores were regressed on an intercept and ipsilateral and contralateral positive-edge density. Density-accounted variance was one minus residual variance divided by total transformed-score variance. Residual Fisher scores were not reinterpreted as individual partial Pearson coefficients across the lobe pairs. PCA used the five standardized raw Fisher scores; its variance fractions describe the alignment-score space only.

## Exploratory clustering and continuous-feature references

K-means was evaluated for $k=2–5$ using the maximum silhouette; Gaussian mixtures were evaluated for $k=1–5$ using BIC. Analyses used all five standardized Fisher alignment scores, separately before and after density residualization. Mixtures used full covariance matrices, regularization $10^{-5}$ and three initializations; convergence was checked, extending the iteration limit where necessary. K-means used ten initializations.

For 199 continuous-feature null replicates per cohort, the 15 MRI features were regressed on the two density covariates. A single-component latent Gaussian copula generated correlated residual features using their empirical residual marginal distributions, after which fitted density contributions were restored. Each replicate reran template correlations, score transformations and the full clustering search. This benchmark tests extra joint segregation beyond the specified feature reference; it is not a randomization of valid complete connectomes. Monte Carlo p was `(1 + exceedances)/(199 + 1)`. BH adjustment covered eight comparisons: two cohorts × two score spaces × two criteria; Holm values were retained as companion results. Stability used 100 random 80% participant subsamples. Random seed was 20261122.

## Anatomical placement tests and multiplicity

At six-lobe resolution, all 720 complete-profile assignments were enumerated, rebuilding pair means after each assignment while holding MRI and distance fixed. Tied placements were retained with their proper multiplicity. Participant-median localization and group-graph association were different endpoints. Main marker-template localization inference was two-sided. BH was the primary correction and Holm the companion.

The weighted group analysis used 20 tests: five templates × two correlation metrics × two distance conditions. Its separate-cohort group sensitivities used 40 tests corrected together. Individual-score median-localization tests used 20 tests per cohort, with HCP and Lausanne identified separately. The families were fixed within those analysis implementations; they do not constitute an experiment-wide adjustment for the project’s preceding exploratory searches. No narrowed family was substituted after inspecting results.

## Additional molecular screens

The 30-region analysis used the published AHBA-to-FreeSurfer derivative [19], restricted to 30 left cortical regions meeting at least 12 tissue samples and four donors, and the retained population of 8,978 variable genes selected for one-to-one-orthologue human-mouse comparisons. Generic continuous profiles were gene-standardized across regions; full-panel overlap used unchanged top-4,000 relative-expression panels. These panels were not relabeled as newly detected protein sets. Profile-assignment tests used 4,999 random assignments plus identity. Two representations × two spatial scopes × HCP/Lausanne/joint endpoints defined the 12-test generic primary family.

The full quantitative lobe analyses used 20,736 named genes from six donor archives with equal donor weighting and left-cortical primary sampling. Top-4,000 eligibility was called separately per lobe using Allen present calls in at least half the matched samples for at least four donors, then ranking relative expression. Candidate cascades and CORUM profiles were reconstructed in those panels. Candidate pairs were catalog-derived hypotheses, and transcript-compatible availability did not establish physical binding. Whole-profile assignments and screen-wide maximum-statistic corrections were retained when selecting among many candidates.

## Data and code availability

MRI sources are the Zhang-provided HCP matrix distribution [14] and the Lausanne dataset [15]; AHBA-derived resources are identified in [2,19]. Analysis code, marker membership and lobe percentages are retained with the project outputs. Individual coefficients, distribution summaries and density/clustering sensitivity tables permit reconstruction of the reported participant-level results. HCP reuse and any subject-level linkage must follow its access and data-use terms. Restricted covariates were not obtained through unauthorized joins. The MRI datasets [14, 15] and gene expression profiling data from the AHBA-derived resources used in this study are publicly available for direct download (https://human.brain-map.org ).

## Ethics and declarations

This draft describes secondary analysis of existing resources and no newly recruited participants. The Lausanne source reports informed consent and approvals from its institutional ethics committee; HCP use is governed by its source consent and data-use framework.

### Acknowledgements

This is the single author contribution. All analyses were conceived, prompted, initiated, and interpreted by the author. Implementation and execution of the analyses were carried out with the assistance of Academia Co-scientist (Anthropic Claude, model Opus 5; GPT-6 Sol), operating on the primary data files under the author's specification and supervision; all reported values were verified by the author against those files. Academia Co-scientist (Anthropic Claude, model Opus 5; GPT-6 Sol) was used for computational analysis, figure generation and initial drafting of parts of the manuscript sections. All outputs were specified, verified and edited by the author, who takes full responsibility for the manuscript. The AI tool is not listed as an author and made no authorship-level contribution.

The authors used Academia Co-scientist (GPT-6 Sol; accessed October-November, 2026) to assist with the retrieval and integration of publicly accessible MRI; gene expression profiling, and protein-annotation datasets, writing analysis code, and preparing preliminary draft figures and captions. The author used different AI assistants (Academia Co-scientist GPT-6 Sol and Anthropic Claude, model Opus 5) for independent cross-validation of the computational analyses outputs generated by the AI assistants and /or the manual curation. The essentially full reproducibility of the AI assistants’ outputs starting the task of complex multi-step computational analyses from the independent retrievals of the public database records was observed. The authors retain responsibility for verifying the data, analyses, references, and final interpretation.

**Conflict of Interest**

The author declares that he has no conflicts of interest with the contents of this article.

# References

1. Van Essen DC, Smith SM, Barch DM, Behrens TEJ, Yacoub E, Uğurbil K, WU-Minn HCP Consortium. The WU-Minn Human Connectome Project: an overview. *NeuroImage*. 2013. https://doi.org/10.1016/j.neuroimage.2013.05.041
2. Hawrylycz MJ, et al. An anatomically comprehensive atlas of the adult human brain transcriptome. *Nature*. 2012. https://doi.org/10.1038/nature11405
3. Richiardi J, et al. Correlated gene expression supports synchronous activity in brain networks. *Science*. 2015. https://doi.org/10.1126/science.1255905
4. Arnatkevičiūtė A, et al. Genetic influences on hub connectivity of the human connectome. *Nature Communications*. 2021. https://doi.org/10.1038/s41467-021-24306-2
5. Fornito A, Arnatkevičiūtė A, Fulcher BD. Bridging the Gap between Connectome and Transcriptome. *Trends in Cognitive Sciences*. Published online 2018. https://doi.org/10.1016/j.tics.2018.10.005
6. Cadwell CR, et al. Development and Arealization of the Cerebral Cortex. *Neuron*. 2019. https://doi.org/10.1016/j.neuron.2019.07.009
7. Zeng M, et al. Reconstituted Postsynaptic Density as a Molecular Platform for Understanding Synapse Formation and Plasticity. *Cell*. 2018. https://doi.org/10.1016/j.cell.2018.06.047
8. Toda T, et al. Long interspersed nuclear elements safeguard neural progenitors from precocious differentiation. *Cell Reports*. 2024. https://doi.org/10.1016/j.celrep.2024.113774
9. Adami A, et al. LINE-1 retrotransposons mediate cis-acting transcriptional control in human pluripotent stem cells and regulate early brain development. *Cell Genomics*. 2025. https://doi.org/10.1016/j.xgen.2025.100979
10. Glinsky GV. Transposable Elements Seed Transcription Factor Binding Sites to Sequence-Specific Double-Stranded DNA Binding TF Networks Contributing to Governance of Primate Brain Evolution. *Journal of Molecular Evolution*. 2026;94:80–126. Published online 17 November 2025. https://doi.org/10.1007/s00239-025-10285-1
11. Glinsky GV. Cooperation of transposable elements to endow global networks of initiators of hybrid assembly pathways of endogenous multiprotein complexes. *Frontiers in Cellular and Infection Microbiology*. 2026;16:1793868. https://doi.org/10.3389/fcimb.2026.1793868
12. Glinsky G. Molecular architecture of TE-seeded chromosome-naive initiation networks of protein-protein interactions delineates the Human Protein Map of the assembly of multiprotein complexes. *arXiv*. 2026. **Preprint**, arXiv:2610.01078. https://arxiv.org/abs/2610.01078
13. Glinsky G. Contribution of chromosome-naïve transposon-seeded network of DNA templates to intracellular pools of protein dimers of liquid-liquid phase-separated condensate-forming proteins. *arXiv*. 2026. **Preprint**, arXiv:2610.41029. https://arxiv.org/abs/2610.41029
14. Zhang Z, Descoteaux M, Zhang J, et al. Mapping population-based structural connectomes. *NeuroImage*. 2018. https://doi.org/10.1016/j.neuroimage.2017.12.064. Matrix distribution: https://github.com/maxwass/brain_data_processing/blob/main/data/scs_desikan.mat
15. Griffa A, Alemán-Gómez Y, Hagmann P. Structural and functional connectome from 70 young healthy adults. *Zenodo*. 2019. **Dataset**. https://doi.org/10.5281/zenodo.2872624

16. Desikan RS, et al. An automated labeling system for subdividing the human cerebral cortex on MRI scans into gyral based regions of interest. *NeuroImage*. 2006. https://doi.org/10.1016/j.neuroimage.2006.01.021
17. Thomas C, et al. Anatomical accuracy of brain connections derived from diffusion MRI tractography is inherently limited. *Proceedings of the National Academy of Sciences USA*. 2014. https://doi.org/10.1073/pnas.1405672111
18. Maier-Hein KH, et al. The challenge of mapping the human connectome based on diffusion tractography. *Nature Communications*. 2017. https://doi.org/10.1038/s41467-017-01285-x
19. French L, Paus T. A FreeSurfer view of the cortical transcriptome generated from the Allen Human Brain Atlas. *Frontiers in Neuroscience*. 2015. https://doi.org/10.3389/fnins.2015.00323

# Figure legends

## Figure 1. Positive HAP constituents-template alignment in each individual human brain connectome

Individual raw Pearson correlations across 15 between-lobe categories are shown for 1,065 HCP participants and 70 Lausanne participants. Every dot is one participant; the five template distributions are displayed separately with median and interquartile-range overlays. All 1,135 participants have positive alignment to all five templates. Exact fractions above zero and .5 and cohort-specific medians are shown below the distributions. Numbers accompanying template names indicate the small claustrum-reference HAP marker sets, not the full constituent catalogs. Families overlap. The .5 line is a descriptive reference rather than a clinical cutoff.

## Figure 2. Participant-wide positive alignment remains after fixed-distance adjustment

Each point pairs the same participant’s raw Pearson coefficient with its distance-adjusted counterpart. Columns separate cohorts; rows separate templates. Every adjusted coefficient remains positive. Panel annotations give exact counts exceeding zero and .5 and the raw-to-adjusted median change. White diamonds mark marginal medians. The dotted diagonal indicates equal coefficients. Adjustment controls the linear contribution of fixed mean MNI distance across lobe-pair categories; it is distinct from between-person density residualization and does not remove every anatomical or technical determinant.

## Figure 3. Empirical continuous reference profiles across individuals

Observed coefficients sorted within each cohort and template show the complete raw and distance-adjusted distributions. The horizontal coordinate is the within-curve order position; matching percentiles across templates do not necessarily denote the same person. Shading covers the central 90% of participants, not a confidence interval. Union 5th/50th/95th percentiles are annotated. The curves quantify the degree of positive alignment without requiring categorical subgroup assignment. They are cohort-specific empirical references, not validated diagnostic norms or parametric demonstrations of unimodality.

## Figure 4. HAP constituents’ molecular template construction and group-level MRI context

The constituents of HAP families defined by claustrum identity-normalized per-lobe percentages and arithmetic-mean pair templates. The union group-level comparison uses the participant-number-weighted combination of within-cohort ranked cortical graphs, yielding $r=.859$. The figure includes family-specific coefficients and the existing exact six-profile assignment results. Group-level coefficients are distinct from within-person coefficients because ranking follows different orders of operations. Their descriptive magnitude and the marker-template localization tests must be interpreted separately; no result passed 5% FDR across the declared weighted 20-test family.

# Positive HAP alignment in every participant

1,135 individual connectomes • two MRI cohorts • five fixed gene-marker templates

**1,135 / 1,135 participants have $r > 0$ for ALL FIVE templates**

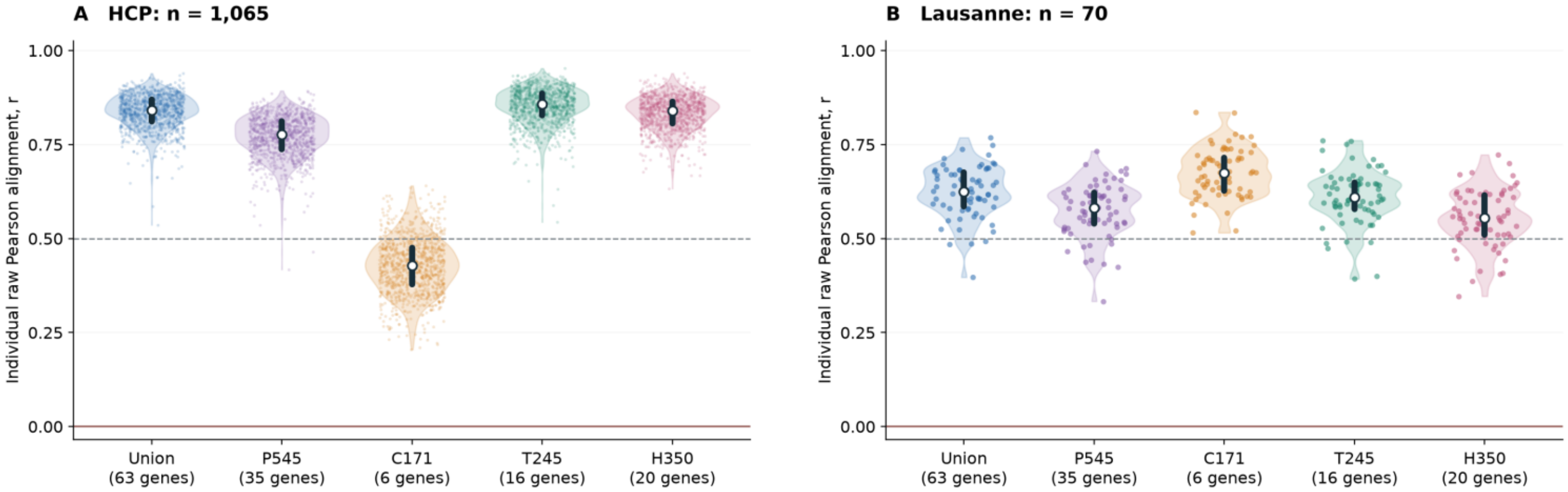

| Template | HCP $r > 0$ | HCP $r > .5$ | HCP median [25th–75th] | Lausanne $r > 0$ | Lausanne $r > .5$ | Lausanne median [25th–75th] |
|---|---|---|---|---|---|---|
| **Union** | **1,065/1,065 (100.0%)** | 1,065/1,065 (100.0%) | 0.841 [0.812–0.869] | **70/70 (100.0%)** | 66/70 (94.3%) | 0.624 [0.585–0.676] |
| **P545** | **1,065/1,065 (100.0%)** | 1,063/1,065 (99.8%) | 0.776 [0.737–0.812] | **70/70 (100.0%)** | 60/70 (85.7%) | 0.582 [0.539–0.622] |
| **C171** | **1,065/1,065 (100.0%)** | 163/1,065 (15.3%) | 0.427 [0.379–0.475] | **70/70 (100.0%)** | 70/70 (100.0%) | 0.674 [0.627–0.714] |
| **T245** | **1,065/1,065 (100.0%)** | 1,065/1,065 (100.0%) | 0.858 [0.828–0.886] | **70/70 (100.0%)** | 64/70 (91.4%) | 0.610 [0.578–0.648] |
| **H350** | **1,065/1,065 (100.0%)** | 1,065/1,065 (100.0%) | 0.840 [0.806–0.864] | **70/70 (100.0%)** | 56/70 (80.0%) | 0.554 [0.510–0.615] |

Each dot is one participant; white centers show medians and dark bars show interquartile ranges.

Gene counts denote the small claustrum-reference sets defining the templates; the catalog families overlap.

$r > .5$ is a descriptive benchmark, not a clinical cutoff. Each participant contributes five correlated scores—not five independent people.

**Figure 1.**

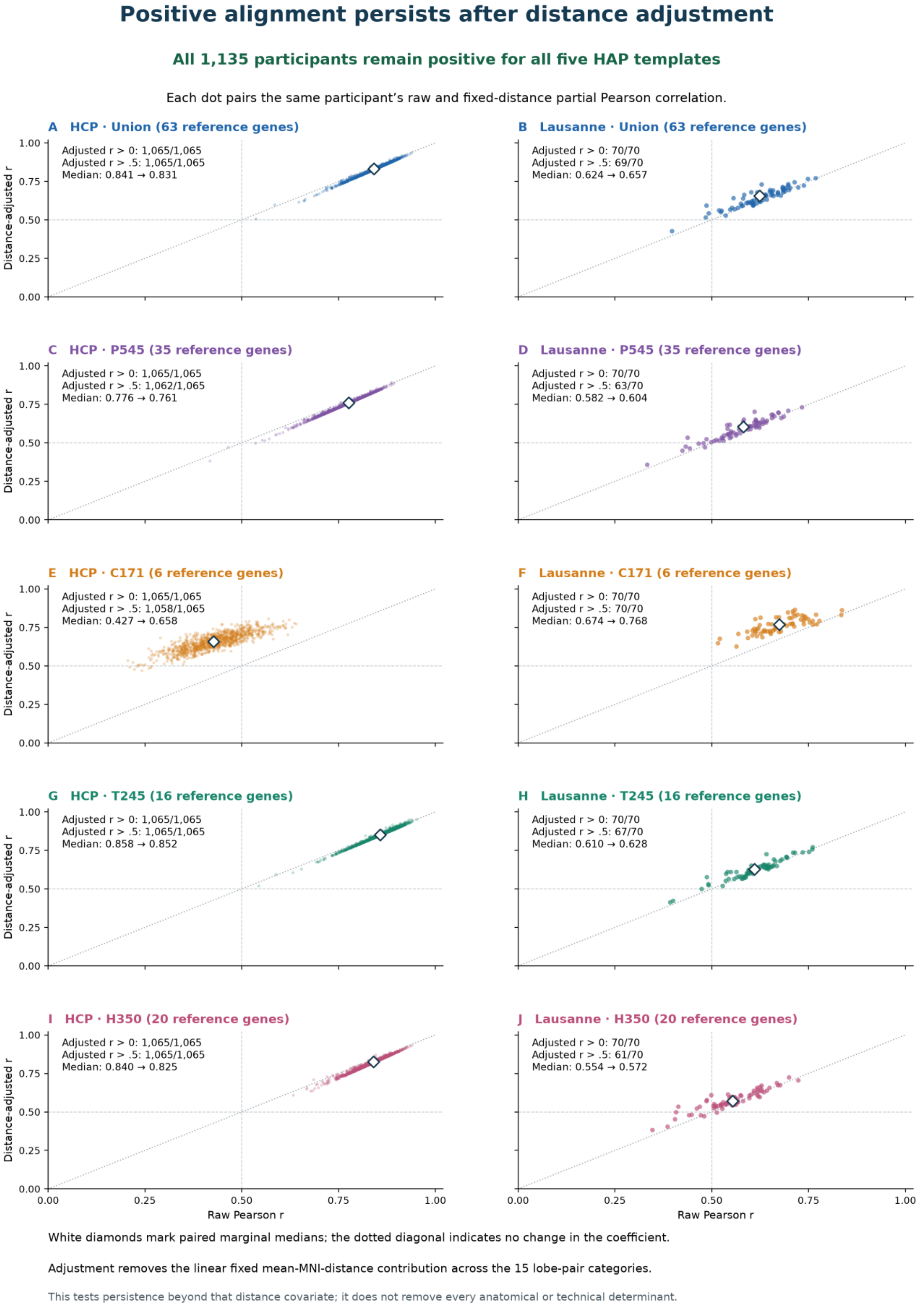

Positive alignment persists after distance adjustment
All 1,135 participants remain positive for all five HAP templates
Each dot pairs the same participant’s raw and fixed-distance partial Pearson correlation.
A HCP · Union (63 reference genes)
Adjusted r > 0: 1,065/1,065
Adjusted r > .5: 1,065/1,065
Median: 0.841 → 0.831
B Lausanne · Union (63 reference genes)
Adjusted r > 0: 70/70
Adjusted r > .5: 69/70
Median: 0.624 → 0.657
C HCP · P545 (35 reference genes)
Adjusted r > 0: 1,065/1,065
Adjusted r > .5: 1,062/1,065
Median: 0.776 → 0.761
D Lausanne · P545 (35 reference genes)
Adjusted r > 0: 70/70
Adjusted r > .5: 63/70
Median: 0.582 → 0.604
E HCP · C171 (6 reference genes)
Adjusted r > 0: 1,065/1,065
Adjusted r > .5: 1,058/1,065
Median: 0.427 → 0.658
F Lausanne · C171 (6 reference genes)
Adjusted r > 0: 70/70
Adjusted r > .5: 70/70
Median: 0.674 → 0.768
G HCP · T245 (16 reference genes)
Adjusted r > 0: 1,065/1,065
Adjusted r > .5: 1,065/1,065
Median: 0.858 → 0.852
H Lausanne · T245 (16 reference genes)
Adjusted r > 0: 70/70
Adjusted r > .5: 67/70
Median: 0.610 → 0.628
I HCP · H350 (20 reference genes)
Adjusted r > 0: 1,065/1,065
Adjusted r > .5: 1,065/1,065
Median: 0.840 → 0.825
J Lausanne · H350 (20 reference genes)
Adjusted r > 0: 70/70
Adjusted r > .5: 61/70
Median: 0.554 → 0.572
Distance-adjusted r
0.00 0.25 0.50 0.75 1.00
Raw Pearson r
0.00 0.25 0.50 0.75 1.00
White diamonds mark paired marginal medians; the dotted diagonal indicates no change in the coefficient.
Adjustment removes the linear fixed mean-MNI-distance contribution across the 15 lobe-pair categories.
This tests persistence beyond that distance covariate; it does not remove every anatomical or technical determinant.

**Figure 2.**

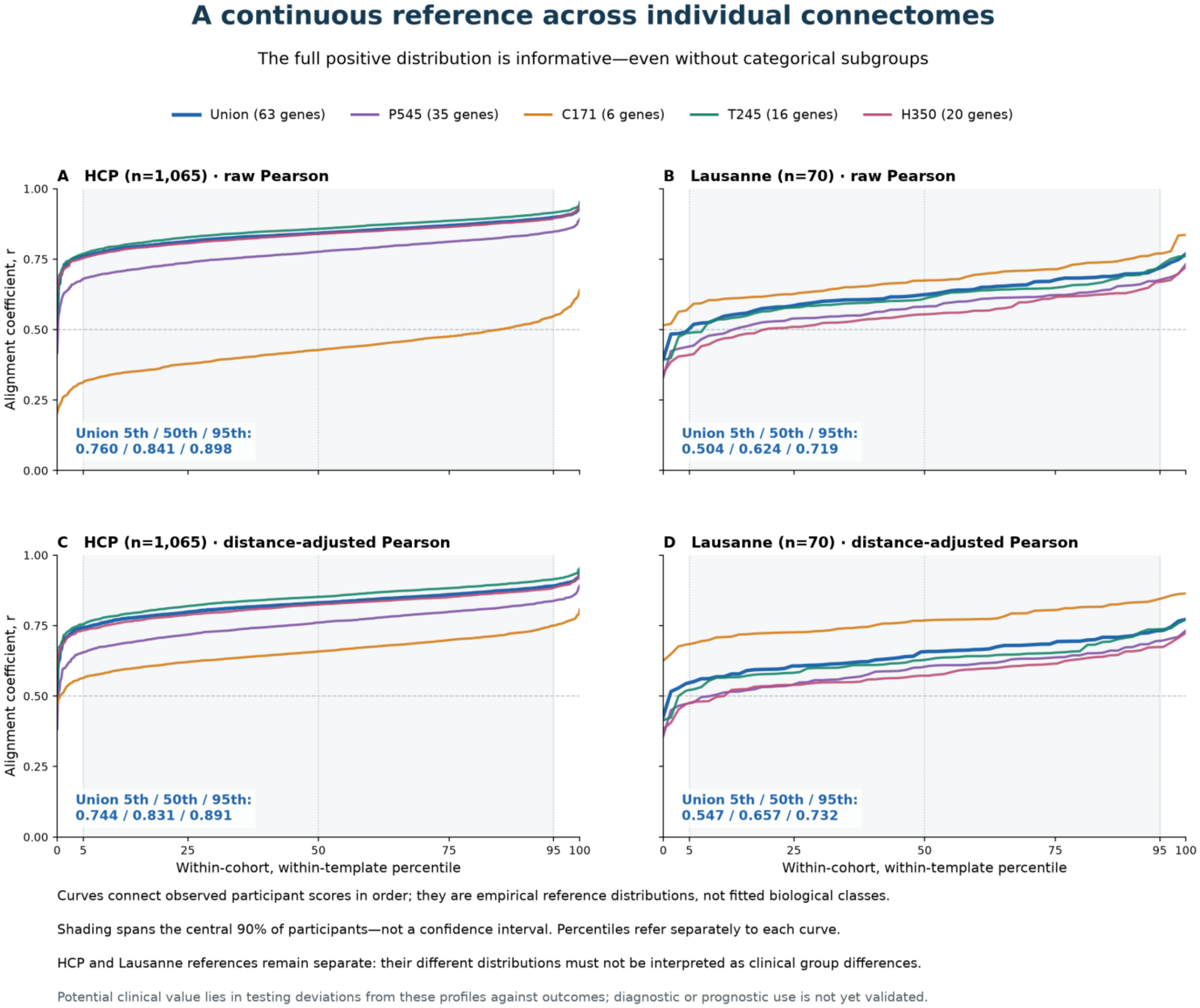

A continuous reference across individual connectomes
The full positive distribution is informative—even without categorical subgroups
Union (63 genes)
P545 (35 genes)
C171 (6 genes)
T245 (16 genes)
H350 (20 genes)
A HCP (n=1,065) · raw Pearson
Alignment coefficient, r
1.00
0.75
0.50
0.25
0.00
Union 5th / 50th / 95th:
0.760 / 0.841 / 0.898
B Lausanne (n=70) · raw Pearson
Union 5th / 50th / 95th:
0.504 / 0.624 / 0.719
C HCP (n=1,065) · distance-adjusted Pearson
Alignment coefficient, r
1.00
0.75
0.50
0.25
0.00
Union 5th / 50th / 95th:
0.744 / 0.831 / 0.891
0 5 25 50 75 95 100
Within-cohort, within-template percentile
D Lausanne (n=70) · distance-adjusted Pearson
Union 5th / 50th / 95th:
0.547 / 0.657 / 0.732
0 5 25 50 75 95 100
Within-cohort, within-template percentile
Curves connect observed participant scores in order; they are empirical reference distributions, not fitted biological classes.
Shading spans the central 90% of participants—not a confidence interval. Percentiles refer separately to each curve.
HCP and Lausanne references remain separate: their different distributions must not be interpreted as clinical group differences.
Potential clinical value lies in testing deviations from these profiles against outcomes; diagnostic or prognostic use is not yet validated.

**Figure 3.**

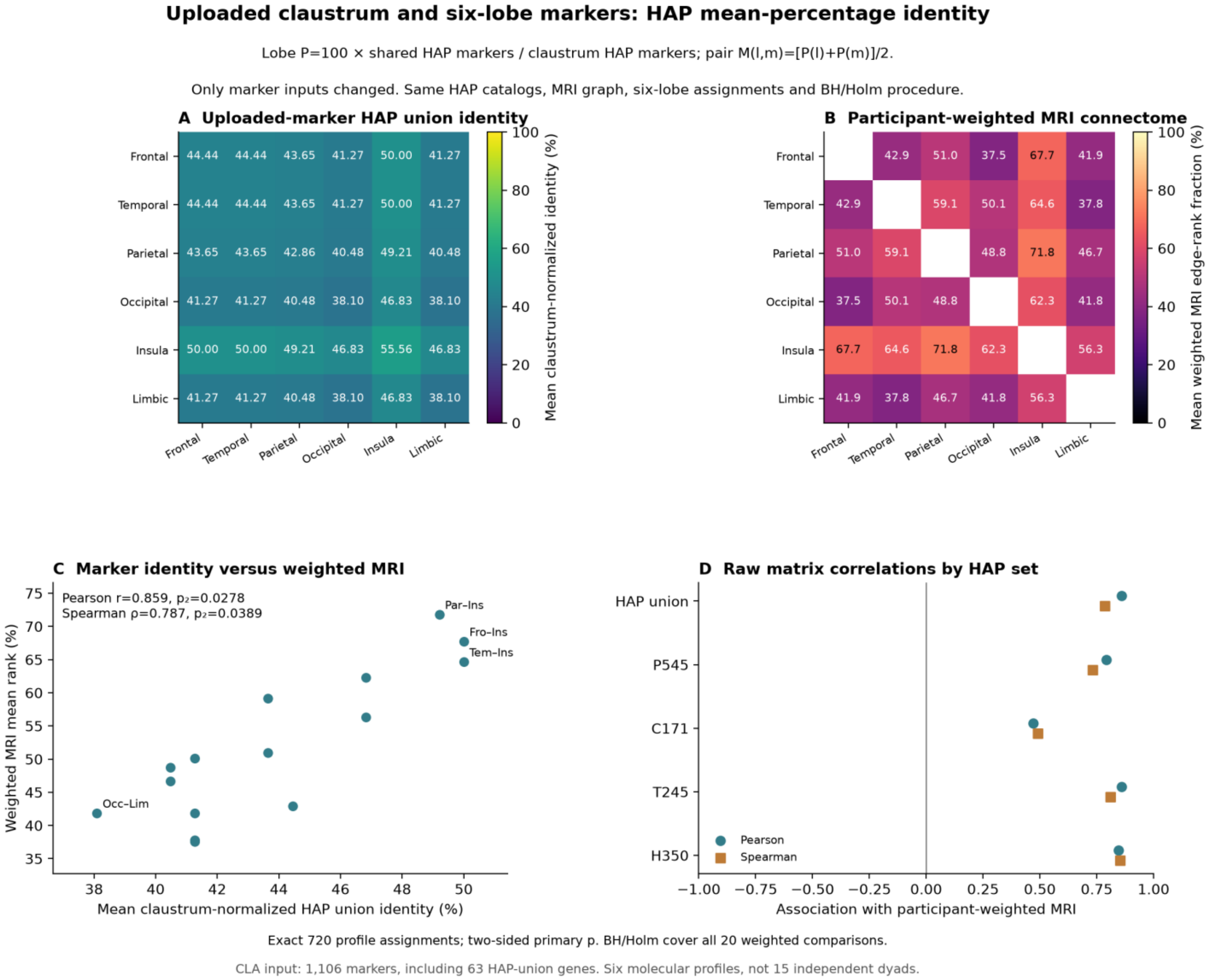

Uploaded claustrum and six-lobe markers: HAP mean-percentage identity
Lobe P=100 × shared HAP markers / claustrum HAP markers; pair M(l,m)=[P(l)+P(m)]/2.
Only marker inputs changed. Same HAP catalogs, MRI graph, six-lobe assignments and BH/Holm procedure.
A Uploaded-marker HAP union identity
Frontal 44.44 44.44 43.65 41.27 50.00 41.27
Temporal 44.44 44.44 43.65 41.27 50.00 41.27
Parietal 43.65 43.65 42.86 40.48 49.21 40.48
Occipital 41.27 41.27 40.48 38.10 46.83 38.10
Insula 50.00 50.00 49.21 46.83 55.56 46.83
Limbic 41.27 41.27 40.48 38.10 46.83 38.10
Frontal Temporal Parietal Occipital Insula Limbic
100 80 60 40 20 0
Mean claustrum-normalized identity (%)
B Participant-weighted MRI connectome
Frontal 42.9 51.0 37.5 67.7 41.9
Temporal 42.9 59.1 50.1 64.6 37.8
Parietal 51.0 59.1 48.8 71.8 46.7
Occipital 37.5 50.1 48.8 62.3 41.8
Insula 67.7 64.6 71.8 62.3 56.3
Limbic 41.9 37.8 46.7 41.8 56.3
Frontal Temporal Parietal Occipital Insula Limbic
100 80 60 40 20 0
Mean weighted MRI edge-rank fraction (%)
C Marker identity versus weighted MRI
Pearson r=0.859, $p_2$=0.0278
Spearman ρ=0.787, $p_2$=0.0389
Par–Ins
Fro–Ins
Tem–Ins
Occ–Lim
75 70 65 60 55 50 45 40 35
Weighted MRI mean rank (%)
38 40 42 44 46 48 50
Mean claustrum-normalized HAP union identity (%)
D Raw matrix correlations by HAP set
HAP union
P545
C171
T245
H350
Pearson
Spearman
−1.00 −0.75 −0.50 −0.25 0.00 0.25 0.50 0.75 1.00
Association with participant-weighted MRI
Exact 720 profile assignments; two-sided primary p. BH/Holm cover all 20 weighted comparisons.
CLA input: 1,106 markers, including 63 HAP-union genes. Six molecular profiles, not 15 independent dyads.

**Figure 4.**